\documentclass[aps,prb,reprint,raggedbottom,amsmath,amssymb,floatfix]{revtex4-2}

\usepackage[utf8]{inputenc}
\usepackage[T1]{fontenc}
\usepackage{graphicx}
\usepackage{xcolor}
\usepackage[normalem]{ulem}
\usepackage{url}

\newcommand{\chg}[1]{#1} 

\begin{document}

\title{Atomistic origin of structural phase evolution and piezoelectric enhancement in Ca$_x$Ba$_{1-x}$TiO$_3$}

\author{M. Baldassin}
\author{R. Machado}
\author{M. Sepliarsky}
\author{M.G. Stachiotti}
\email[Contact author: ]{stachiotti@ifir-conicet.gov.ar} 
\affiliation{Instituto de Física Rosario, Universidad Nacional de Rosario, 27 de Febrero 210 Bis, (2000) Rosario, Argentina.}

\begin{abstract}
Understanding dopant-induced enhancements at the microscopic level is crucial for developing high-performance lead-free piezoelectrics. Using first-principles-based atomistic simulations, we investigate the effect of Ca doping in Ca$_x$Ba$_{1-x}$TiO$_3$ solid solutions. Our model accurately reproduces the temperature-composition phase diagram, resolving long-standing experimental contradictions by establishing that the Curie temperature and tetragonality reach their maximum values at $x=0.15$. We find that Ca$^{2+}$ ions undergo a large, stable off-center displacement without hopping-type relaxation. This persistent local distortion identifies the size-mismatch mechanism as the primary driving force, distinguishing Ca from conventional relaxational-type dopants. Crucially, local polarizations in the room-temperature tetragonal phase are significantly misaligned with the [001] polar axis. This Ca-induced angular disorder softens the overall energy landscape and enhances the collective polar compliance under an applied electric field. Cell-resolved calculations reveal that this enhancement does not originate from a simple site-by-site effect, but rather stems from a cooperative dual-sublattice mechanism: the rigid Ca sublattice acts as a structural catalyst that elastically softens the matrix via local volume contraction and angular disorder, while the compliant Ba sublattice accommodates and dominates the resulting longitudinal piezoelectric response. Ultimately, these findings establish local angular disorder and spatial correlation as fundamental design principles for optimizing electromechanical performance in BaTiO$_3$-based and related lead-free piezoceramics.
\end{abstract}


\maketitle

\section{Introduction}

Barium titanate (BaTiO$_3$, BT) is one of the most extensively studied functional materials due to its excellent dielectric, ferroelectric, and piezoelectric properties. It is widely utilized in a variety of electro-optic, dielectric, and electromechanical applications \cite{b1,b2,b3,b4}. To tailor its functional behavior for specific technologies, various dopant ions can be introduced at the A-site of the BT perovskite structure. For instance, doping with isovalent Sr$^{2+}$ ions is commonly used to tune dielectric properties. In this case, the three phase transition temperatures of BT decrease continuously with increasing Sr content, coinciding near $x\approx0.2$ \cite{b5}. This effect is typically attributed to chemical pressure caused by a reduction in cell volume, as the ionic radius of Sr$^{2+}$ (0.144~nm) is smaller than that of Ba$^{2+}$ (0.161~nm).

Ca$^{2+}$ is another A-site dopant that introduces chemical pressure. Due to its even smaller ionic radius (0.134~nm), the resulting decrease in unit cell volume is more pronounced than with Sr \cite{b6}. However, in Ca$_x$Ba$_{1-x}$TiO$_3$ (BCT) solid solutions, the Curie temperature ($T_C$) remains nearly constant up to the solubility limit of Ca. This stability is believed to result from a compensation mechanism: the suppression of ferroelectricity due to lattice contraction is effectively offset by the off-center displacement of Ca$^{2+}$ ions. This displacement enhances local polarization and stabilizes the ferroelectric phase.

Despite this general understanding, the reported influence of Ca on $T_C$ is highly inconsistent. While some experimental studies report a minor decrease in $T_C$ across the entire composition range \cite{b7,b8}, others indicate a non-linear variation, including a maximum $T_C$ value. Specifically, this maximum has been reported at $x=0.08$ based on dielectric measurements \cite{b9} and at $x=0.15$ using X-ray diffraction \cite{b6}.

The local structure of the Ca A-site dopant in BT has been extensively investigated using both experimental techniques \cite{b7,b10,b11} and first-principles calculations \cite{b7,b11,b12,b13}. Crucially, results regarding its off-center displacement remain contradictory. For instance, DFT calculations by D. Fu et al. \cite{b7} suggested that the lowest-energy configuration in the tetragonal phase involves a Ca ion displacement along the [113] direction. This finding was unexpected, as this direction does not align with the spontaneous polarization of the tetragonal or rhombohedral phases. It was therefore proposed that the observed tetragonal symmetry results from thermal and spatial averaging over nearly degenerate configurations, given the low energy barrier for Ca migration between equivalent [113] positions.

Subsequent experimental work aimed to clarify this local structure. Refinements of instantaneous atomic positions, achieved by fitting multiple data types, revealed that Ca atoms in Ca$_{0.3}$Ba$_{0.7}$TiO$_3$ exhibit significant polar displacements along the [111] directions---specifically toward the three oxygen atoms forming a face of the TiO$_6$ octahedron \cite{b6}. This suggested that Ca ferroelectric displacements indirectly enhance the off-centering of Ti ions. Further evidence of Ca off-centering was obtained by combining XANES spectroscopy with DFT calculations \cite{b11}, which found Ca atoms to be displaced relative to Ba along the tetragonal $c$-axis, with the off-center component oriented along the [001] direction.

Beyond the structural debate, a significant controversy persists regarding the impact of Ca substitution on the piezoelectric performance of BCT. On one hand, Kimura et al. \cite{b14} reported a systematic enhancement of the longitudinal piezoelectric coefficient ($d_{33}$) with increasing Ca content, a trend they attributed to the softening of the A-site--O (A$_1$[TO$_2$]) vibrational mode. On the other hand, this view is challenged by studies suggesting that the piezoelectric response does not increase indefinitely, but instead reaches a peak at a critical concentration of $x = 0.07$ \cite{b7}.

These discrepancies---concerning both the local structural behavior of Ca dopants and their effect on macroscopic properties---highlight the limitations of static, zero-temperature calculations and time-averaged experimental techniques. Finite-temperature atomistic simulations offer a powerful framework to bridge these descriptions by explicitly accounting for thermal fluctuations, dynamic disorder, and local structural heterogeneities.

In this work, we employ a multiscale simulation approach---integrating first-principles calculations with a polarizable shell model---to systematically investigate the finite-temperature behavior and functional properties of BCT solid solutions through Molecular Dynamics (MD). This framework enables us to construct the temperature--composition phase diagram and elucidate the microscopic nature of Ca off-center displacements. Crucially, we demonstrate that Ca substitution induces a persistent local angular disorder that acts as a structural catalyst, driving a cooperative, dual-sublattice mechanism that enhances the macroscopic dielectric and piezoelectric performance.

\section{Computer simulation approach}

The approach used in this work models each ion as a charged core connected to a massless charged shell (shell model), where the equilibrium core-shell distance represents the ion's electronic polarization. Interactions between atomic species are described by interatomic potentials that include harmonic and fourth-order core-shell couplings ($k_2$ and $k_4$), long-range Coulombic forces, and short-range repulsive interactions. The model parameters for a specific material are determined by fitting first-principles calculations. This atomistic approach, combined with molecular dynamics (MD) simulations, has proven to be a powerful tool for predicting the behavior of ferroelectric compounds at finite temperatures \cite{b15,b16}.

The atomistic model used in this study involves a previously developed BaTiO$_3$ potential \cite{b17} as its basis, supplemented by a newly developed set of Ca--O potentials. These new potentials were parametrized by fitting to energy profiles derived exclusively from first-principles calculations, with no experimental data used in the fitting process. Specifically, a Born--Mayer potential ($V(r) = A\,e^{-r/\rho}$) was employed for Ba--O, Ca--O, and Ti--O interactions, while a Buckingham potential ($V(r) = A\,e^{-r/\rho} - C/r^6$) described the O--O interactions. To maintain compatibility with the original BaTiO$_3$ model, the substitutional Ca impurity is treated as isovalent, being effectively charge-neutral relative to the Ba site it replaces. Consequently, although both A-site species carry the same total ionic charge, the differences between Ba$^{2+}$ and Ca$^{2+}$ arise from their distinct core-shell charge distributions, their local polarizabilities, as well as their specific short-range interactions. This approach has been widely used to study various compounds within the shell model framework \cite{b18,b19}, supported by first-principles results \cite{b20}. Specifically, the same BaTiO$_3$ model employed in this work has already been used to simulate Mg-doped BaTiO$_3$ \cite{b17}, BaZr$_x$Ti$_{1-x}$O$_3$ solid solutions \cite{b21}, and BaTiO$_3$--BaZrO$_3$ nanocomposites \cite{b22}. More details of the fitting procedure for the Ca$_x$Ba$_{1-x}$TiO$_3$ solid solutions are presented in the section 1 of the Supplemental Material (SM)\chg{~\cite{bSM}}.

The first-principles calculations were performed using the PBEsol functional within the generalized gradient approximation \cite{b23}, as implemented in the VASP package \cite{b24}. This functional was chosen for its accuracy in predicting volume-dependent properties and its consistency with the existing BaTiO$_3$ potential \cite{b17}.

Molecular Dynamics (MD) simulations were carried out using the DL\_POLY package \cite{b25} to systematically investigate phase transitions as a function of composition and temperature. Ca$^{2+}$ cations were randomly distributed across the A-sites of the perovskite lattice. The simulations were conducted in the isothermal-isostress (NST) ensemble, permitting the fluctuation of all lattice parameters and cell angles. Periodic boundary conditions were implemented for simulation boxes containing 13720 atoms ($14\times14\times14$ unit cells). Each simulation sequence involved a 5~ps thermalization period, followed by an additional 50~ps production run using a time step of 0.4~fs. For the microscopic analysis at room temperature, an additional 400~ps production run was performed.

To characterize the local behavior of the system, we define the local polarization as the dipole moment per unit volume of a perovskite cell considered here as centered at the A site (Ba or Ca atoms). The dielectric and piezoelectric coefficients were computed at selected temperatures by the changes produced by applied electric fields in the polarization and in strains components, respectively.

\section{Results}

\subsection{Phase Diagram of Ca$_x$Ba$_{1-x}$TiO$_3$ Solid Solutions}

Molecular Dynamics (MD) simulations were employed to investigate the temperature-driven phase transition sequence in Ca$_x$Ba$_{1-x}$TiO$_3$ solid solutions as a function of Ca concentration. The underlying BaTiO$_3$ atomistic model \cite{b17} accurately reproduces the canonical phase sequence (R $\rightarrow$ O $\rightarrow$ T $\rightarrow$ C). Due to the model's inherent underestimation of the Curie temperature ($T_C$), the temperature scale was rescaled to match the experimental $T_C$ value for pure BT. This adjustment resulted in T--O and O--R transition temperatures, as well as lattice parameters, that show good agreement with experimental data \cite{b17}.

\begin{figure}[tbp]
\includegraphics[width=\columnwidth]{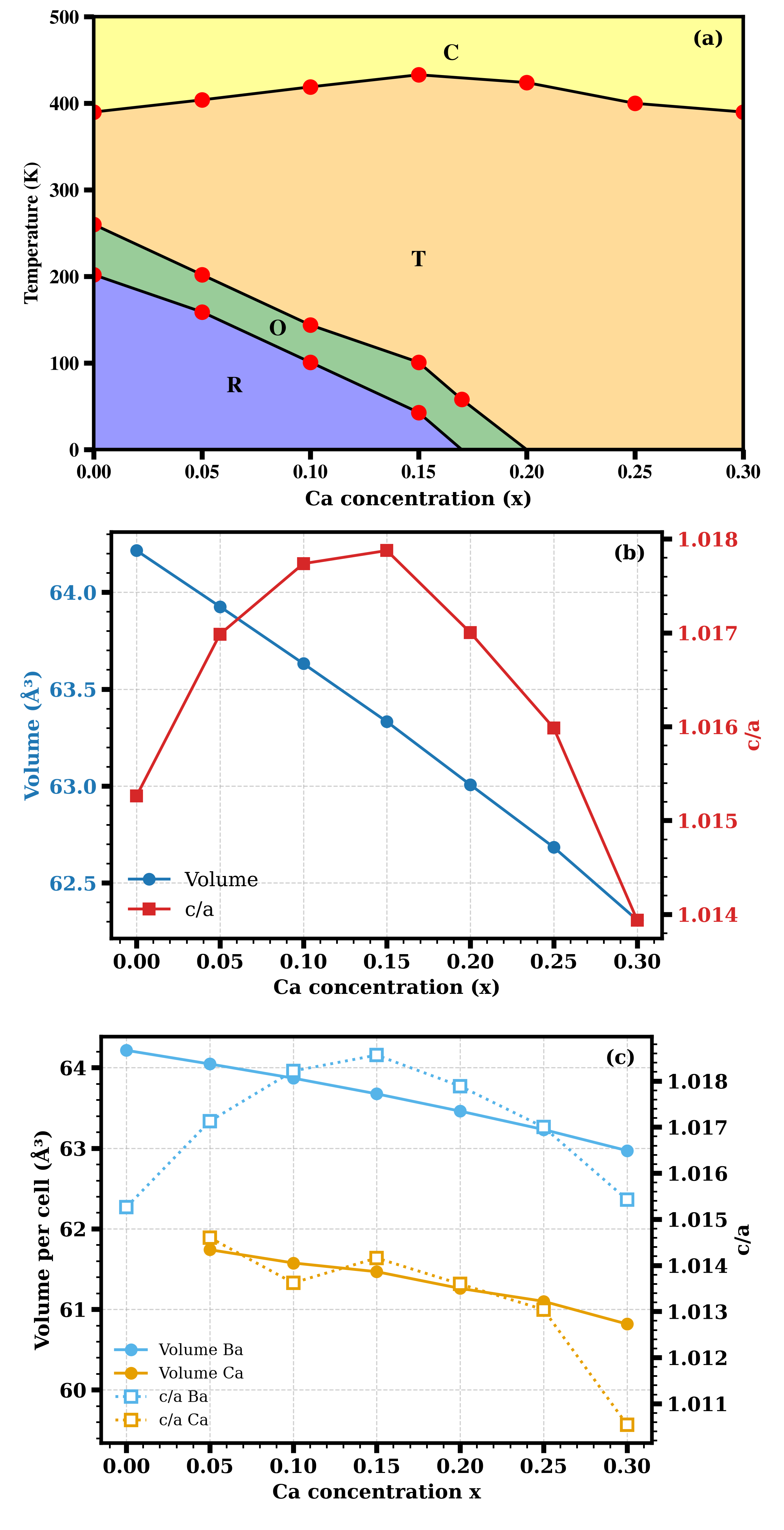}
\caption{(a) Phase diagram for Ca$_x$Ba$_{1-x}$TiO$_3$ solid solutions ($x < 0.3$), illustrating the crystalline phases as a function of temperature and calcium concentration. (b) The variation of the unit-cell volume and the $c/a$ ratio as a function of calcium concentration for the room-temperature tetragonal phase. (c) Deconvolution of the individual Ca and Ba sublattice contributions to the local unit-cell volume (left axis) and $c/a$ ratio (right axis), highlighting the local peak in tetragonality at $x=0.15$.}
\label{fig:phase}
\end{figure}

The structural phase behavior as a function of Ca doping is summarized in the temperature-composition phase diagram shown in Figure~\ref{fig:phase}(a). This diagram, covering solid solutions with $x<0.3$, demonstrates good overall agreement with experimental findings. Specifically, increasing the Ca concentration leads to a systematic decrease in the R--O and O--T transition temperatures, suggesting that Ca ions destabilize the low-temperature ferroelectric phases. Conversely, the $T_C$ exhibits less sensitivity to Ca concentration, showing a slight maximum at $x=0.15$. This $T_C$ maximum is in excellent alignment with values obtained from X-ray diffraction experiments \cite{b6}.

This complex thermal evolution results from a competition between two primary effects: the overall lattice contraction due to the smaller ionic radius of Ca$^{2+}$ (compared to Ba$^{2+}$), and the strong local off-center displacement of the Ca$^{2+}$ ions. While lattice contraction promotes a more cubic, high-temperature structure, the local Ca displacement stabilizes ferroelectric distortions. The compositional dependence of the unit-cell volume and the $c/a$ ratio for the room-temperature tetragonal phase is presented in Figure~\ref{fig:phase}(b) to further illustrate these effects. The unit-cell volume contracts continuously with increasing Ca concentration. The observed linear decrease in unit-cell volume, from 64.2~\AA$^3$ for pure BT to 62.3~\AA$^3$ at $x=0.3$, shows excellent agreement with experimental data \cite{b6}. Conversely, the $c/a$ ratio displays a behavior that mirrors the Curie temperature trend, peaking at a maximum of 1.018 at $x=0.15$. This close relationship suggests a strong correlation between $T_C$ and tetragonality, consistent with experimental observations \cite{b6}.

\begin{figure*}[!tp]
\includegraphics[width=0.9\textwidth,height=0.4\textheight,keepaspectratio]{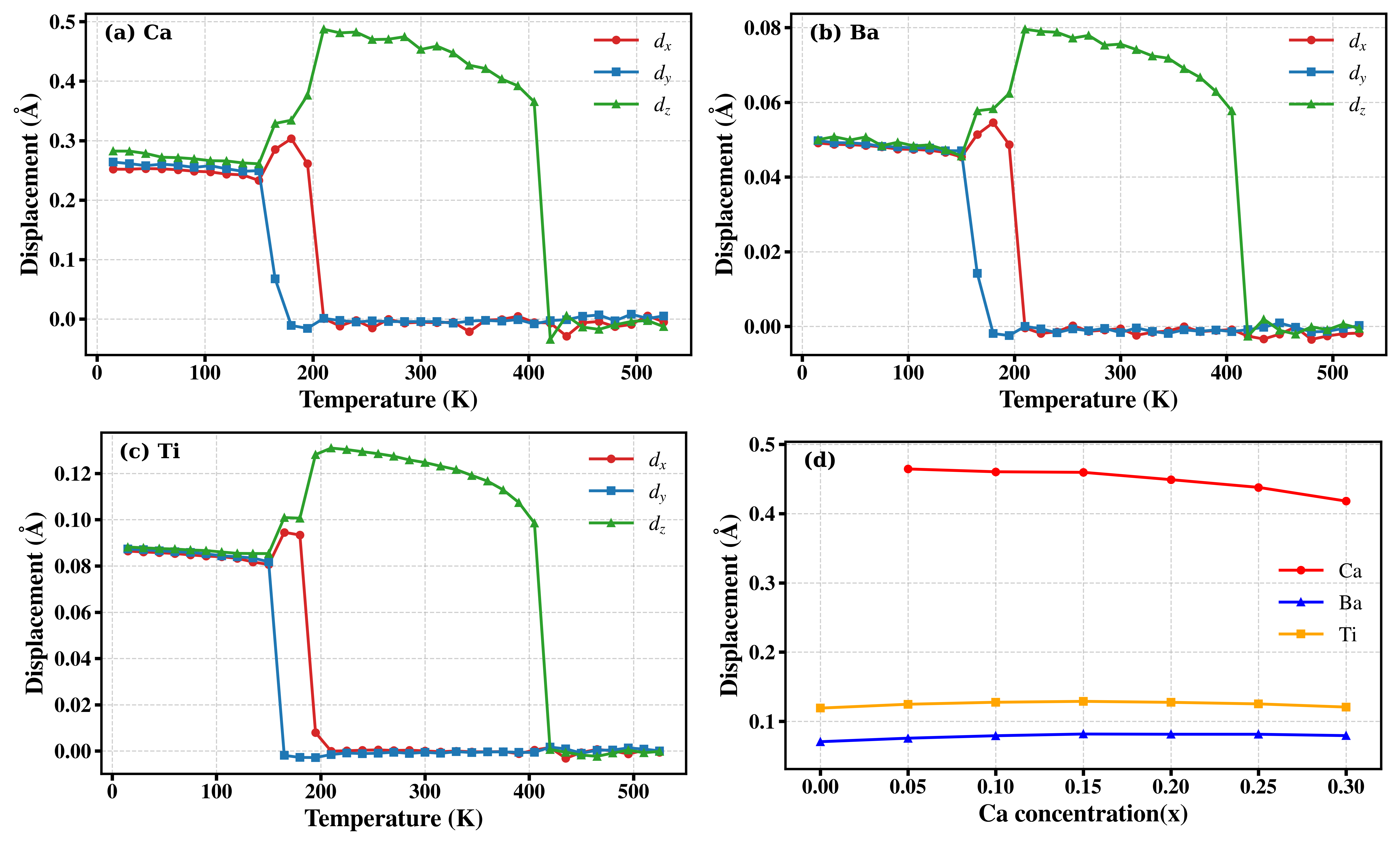}
\caption{The average off-center atomic displacements as a function of temperature for calcium (a), barium (b) and Ti (c) atoms in the Ca$_{0.05}$Ba$_{0.95}$TiO$_3$ solid solution. The dependence of the average off-center displacements for Ca, Ba, and Ti on Ca concentration in the room-temperature phase is shown in Panel (d).}
\label{fig:disp}
\end{figure*}

To decouple the structural role of each chemical species, we calculated the individual contributions of the Ca and Ba sublattices to the unit-cell volume and $c/a$ ratio. The results, summarized in figure~\ref{fig:phase}(c), show that both sublattices undergo a continuous volume contraction as the calcium content increases. The local volume of the Ca sublattice ($V_{\mathrm{Ca}}$) is systematically smaller than that of the Ba sublattice ($V_{\mathrm{Ba}}$) across the entire composition range, decreasing from 61.76~\AA$^3$ at $x=0.05$ to 60.83~\AA$^3$ at $x=0.30$, compared to the reduction from 64.06~\AA$^3$ to 63.00~\AA$^3$ observed for Ba. This substantial difference directly confirms the structural accommodation of the smaller Ca$^{2+}$ ions within the host matrix. Crucially, the local tetragonality ($c/a$ ratio) reveals that the sublattices contribute differently to the overall ferroelectric distortion. While the Ca sublattice exhibits a stable $c/a$ ratio around 1.013--1.014 before decreasing at higher concentrations, the Ba sublattice displays a pronounced maximum of 1.0185 at $x=0.15$. This local peak demonstrates that the macroscopically observed maximum in tetragonality and $T_C$ is closely tied to the Ba sublattice response. Beyond $x=0.15$, the $c/a$ ratios of both sublattices contract simultaneously---dropping to 1.011 for Ca and 1.015 for Ba at $x=0.30$---which explains the overall degradation of the tetragonal distortion ($c/a=1.014$) due to the prevailing lattice volume contraction.

We note that some experiments have reported a slight decrease in $T_C$ across the entire $x$ range \cite{b7,b8}. The most probable cause for this discrepancy relates to the Ca site occupancy within the BT crystal structure. Depending on the BT stoichiometry and synthesis conditions, Ca can occupy the octahedral B-site as an acceptor dopant or the A-site via isovalent substitution \cite{b26,b27,b28}. Critically, B-site Ca impurities are known to decrease the Curie temperature \cite{b28}, which provides a plausible explanation for the varying experimental outcomes reported in the literature \cite{b6,b7,b8,b9}.

We initiate the analysis of ionic displacements in the BCT solid solution with the $x=0.05$ composition, which exhibits the R--O--T--C phase transition sequence. Figure~\ref{fig:disp} illustrates the temperature dependence of the average off-center displacements for Ca (Fig.~\ref{fig:disp}a) and Ba (Fig.~\ref{fig:disp}b) atoms. These displacements are calculated relative to the geometric center of the A-site twelve-fold coordinated oxygen cage. For completeness, Figure~\ref{fig:disp}(c) displays the average off-center displacements of Ti relative to the center of the oxygen octahedron.

The average atomic displacements align with the direction of the macroscopic polarization in the material's various ferroelectric phases: $\langle111\rangle$ in the rhombohedral, $\langle011\rangle$ in the orthorhombic, and $\langle001\rangle$ in the tetragonal phase. A crucial distinction, however, is the significant difference in the magnitude of the A-site displacements. The Ca displacements are consistently and substantially larger than those of Ba across all temperature ranges and phases. For instance, at room temperature, the off-center displacement of Ca along the $\langle001\rangle$ direction is approximately 0.46~\AA, which is six times greater than the 0.08~\AA\ displacement observed for Ba.

It is relevant to distinguish the Ca$^{2+}$ ion dynamics observed in our simulations from the relaxational behavior found in other off-center A-site impurities, such as Li$^+$ in KTaO$_3$ \cite{b29} or KNbO$_3$ \cite{b30}. In those reference systems, the impurity ions exhibit a dynamic relaxation, which involves hopping between different equivalent off-center $\langle001\rangle$ positions. For example, the average local displacement of Li$^+$ along the $\langle111\rangle$ direction in the rhombohedral phase of KNbO$_3$ \cite{b30} is a time-averaged position resulting from these ionic relaxations among $\langle001\rangle$ off-center sites, rather than a static offset. In sharp contrast, our findings reveal no such relaxational dynamics for the Ca$^{2+}$ ions within the timescale of the simulations (and this holds true even in tests with an extended simulation time of 400~ps). Instead, the Ca$^{2+}$ ions undergo vibrations around a single, stable off-center position that closely aligns with the direction of the overall macroscopic polarization in each ferroelectric phase (R, O, or T).

Figure~\ref{fig:disp}(d) illustrates the dependence of the average off-center displacements of the atoms on Ca concentration in the room-temperature tetragonal phase. The displacements of the Ca ions show no significant changes across different $x$-values. However, a slight decrease is observed for $x>0.15$, where the displacement drops from 0.46~\AA\ to 0.42~\AA\ at $x=0.3$. The Ti off-center displacement directly correlates with the $c/a$ tetragonality shown in Figure~\ref{fig:phase}(b). The magnitude of the Ti displacements in the solid solutions is consistently slightly larger than the 0.119~\AA\ value for pure BT, reaching a maximum of 0.129~\AA\ at $x=0.15$. Therefore, while the primary enhancement of the polarization in Ca-doped BaTiO$_3$ is attributed to the large off-center displacement of Ca atoms, a minor additional contribution arises from the influence of Ca on the Ti off-centering.

The significantly large off-center displacement of the Ca$^{2+}$ ion, which is considerably greater than that of the Ba$^{2+}$ ion, indicates a strong stereochemical effect. Since Ca$^{2+}$ has a smaller ionic radius compared to Ba$^{2+}$, it is able to ‘rattle’ within the oxygen cage, leading to a strong coupling with the local polarization. This unique behavior highlights the distinct role of Ca in influencing the local ferroelectric properties of the solid solution.

\subsection{Local Structure}
\label{sec:local}

\begin{figure}[tbp]
\includegraphics[width=\columnwidth]{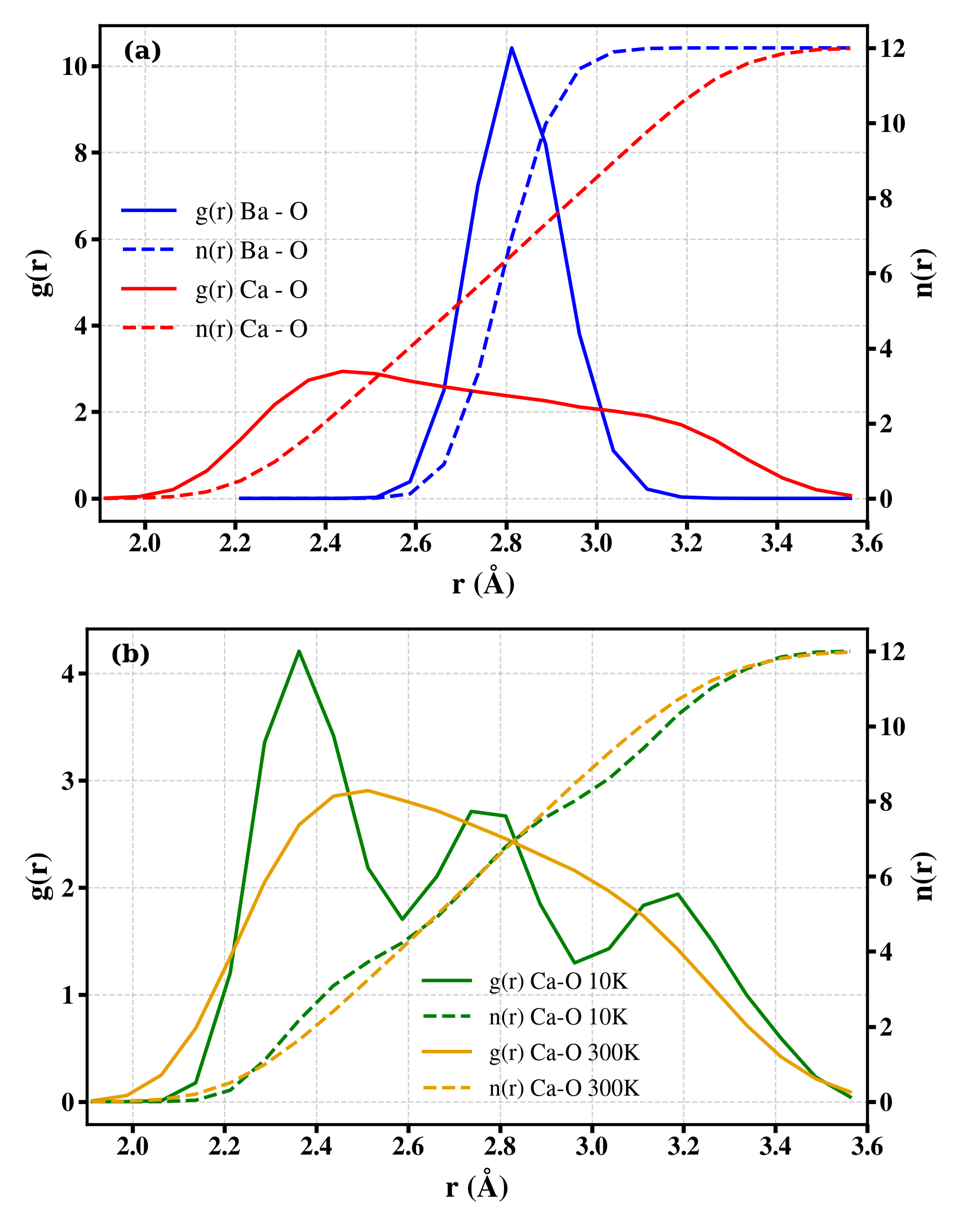}
\caption{(a) Pair distribution functions (PDFs) for Ca-O (red) and Ba-O (blue) pairs, illustrating the short-range atomic correlations for the $x=0.05$ solid solution at room temperature. (b) PDF for the Ca-O pair for the $x=0.3$ solid solution at 10~K (green) and 300~K (red).}
\label{fig:pdf}
\end{figure}

We initiated our local structure analysis by calculating Pair Distribution Functions (PDFs). These PDFs offer a direct measure of local atomic displacements and are instrumental in characterizing the ‘rattling’ effect of the Ca ions within the oxygen cage. Figure~\ref{fig:pdf}(a) displays the calculated Ca--O and Ba--O PDFs for the $x=0.05$ solid solution at room temperature.

The Ca--O PDF exhibits a significantly broader peak compared to the Ba--O pair. This feature directly reflects the much larger off-center displacement and vibrational amplitude of the smaller Ca ion. This clear distinction in the A-site ion behavior provides strong support for the size-mismatch mechanism as the primary driving force behind the observed local distortions. Furthermore, the Ca--O and Ba--O PDFs obtained from our simulations are in qualitative agreement with experimental results \cite{b6}.

Figure~\ref{fig:pdf}(b) displays PDFs for the Ca--O pair at the $x=0.3$ concentration. Since the system remains tetragonal across all temperatures below $T_C$ at this concentration, we compare PDFs at room temperature and low temperature (10~K). Comparing the 10~K PDF minimizes peak broadening from thermal fluctuations, providing a clearer view of the interatomic distances. The off-centering of Ca atoms within the oxygen cage results in distinct short, medium, and long Ca--O bonds, which manifest as the characteristic triple-peak signature of the tetragonal phase. The integrated value of each peak is close to 4, indicating that the Ca atoms primarily displace along a direction near $\langle001\rangle$. Despite minimal thermal fluctuations at 10~K, the three peaks in Figure~\ref{fig:pdf}(b) remain broad, which strongly suggests the presence of static disorder.

\begin{figure*}[!tp]
\includegraphics[width=0.9\textwidth,height=0.4\textheight,keepaspectratio]{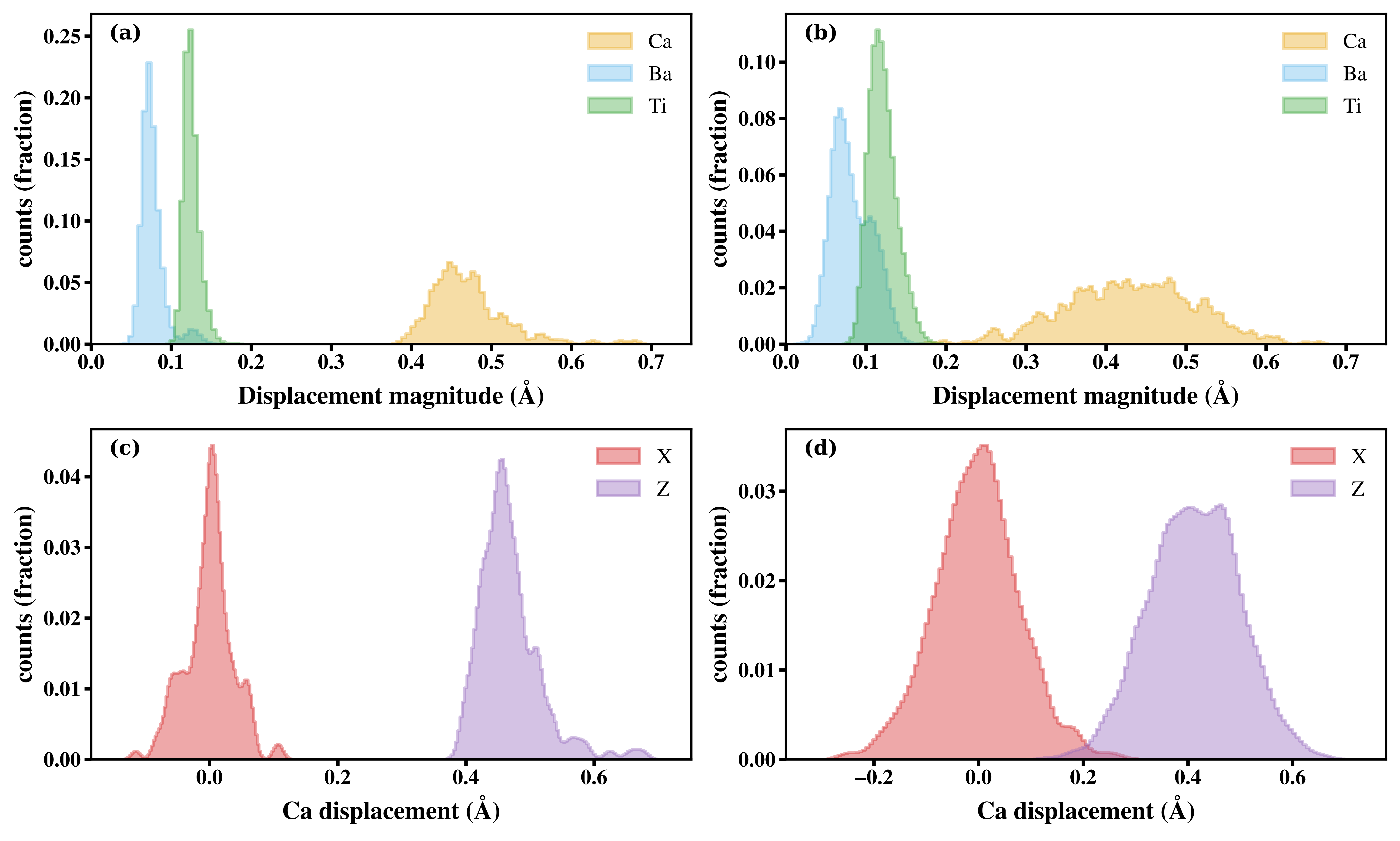}
\caption{(a, b) Histograms of the off-center displacements for Ca, Ba, and Ti atoms in the $x = 0.05$ (a) and $x = 0.3$ (b) solid solutions at room temperature. Note the significantly broader distribution of Ca displacements compared to the sharper peaks of Ba and Ti. (c, d) Decomposition of the Ca off-center displacement into its Cartesian components ($x$ and $z$) for $x = 0.05$ (c) and $x = 0.3$ (d). The broadening and shifts in these components illustrate the emergence of angular disorder as Ca concentration increases.}
\label{fig:hist}
\end{figure*}

To more effectively decouple the contributions of vibrational effects from static disorder---which are typically convoluted in the PDFs---we present histograms of the average local displacements for Ca, Ba, and Ti atoms in Figure~\ref{fig:hist}. These average local displacements were calculated by averaging the local displacement of each ion over the MD simulation time. The resulting histograms thus offer a direct visualization of the static displacement distribution, enabling a clearer analysis of the role of disorder. Figures~\ref{fig:hist}(a) and \ref{fig:hist}(b) present the histograms for the room-temperature tetragonal phase at Ca contents of $x=0.05$ and $x=0.3$, respectively. While the average off-center displacements of Ca ions remain largely consistent across varying $x$-values (as demonstrated in Fig.~\ref{fig:disp}d), their dispersion increases markedly as the Ca content rises. This high dispersion, clearly visualized in the histograms, is a direct manifestation of the Ca ion's ‘rattling’ effect within its oxygen cage. A smaller, yet noticeable, influence is also observed on the narrower displacement distributions for Ba and Ti ions, which are indirectly affected by the Ca concentration. The substantial increase in the Ca displacement dispersion suggests that Ca doping creates a more disordered local environment as its concentration increases, highlighting its unique role in influencing local disorder within the solid solution. To analyze the dispersion of Ca off-center displacements in greater detail within the room-temperature tetragonal phase, we decompose the displacement vectors into Cartesian coordinates: $d_z$ (parallel to the macroscopic polarization) and $d_x$ and $d_y$ (perpendicular to the macroscopic polarization).

Figures~\ref{fig:hist}(c) and \ref{fig:hist}(d) present the histograms for the $d_z$ and $d_x$ components for a Ca content of $x=0.05$ and $x=0.3$, respectively ($d_y$ results are similar to $d_x$). A crucial finding from this decomposition is the presence of significant off-center Ca displacements that deviate from the $z$-axis, as captured by their non-zero $x$ and $y$ components. Despite the macroscopic polarization being strictly aligned with the $z$-direction (i.e., $P_x = P_y = 0$) in the tetragonal phase, the Ca ions exhibit notable displacements along $x$ and $y$. The magnitude of these $d_x$ and $d_y$ components is comparable to the Ba and Ti displacement along the $z$-axis (approx. 0.08 and 0.12~\AA), confirming that the Ca ions are significantly displaced from the $\langle001\rangle$ axis in the local sense. This means that, at any given moment, the Ca ion's local polarization vector is not aligned with the macroscopic $\langle001\rangle$ direction, resulting in a local displacement field that deviates from the overall crystallographic symmetry.

\begin{figure*}[!tp]
\includegraphics[width=0.9\textwidth,height=0.75\textheight,keepaspectratio]{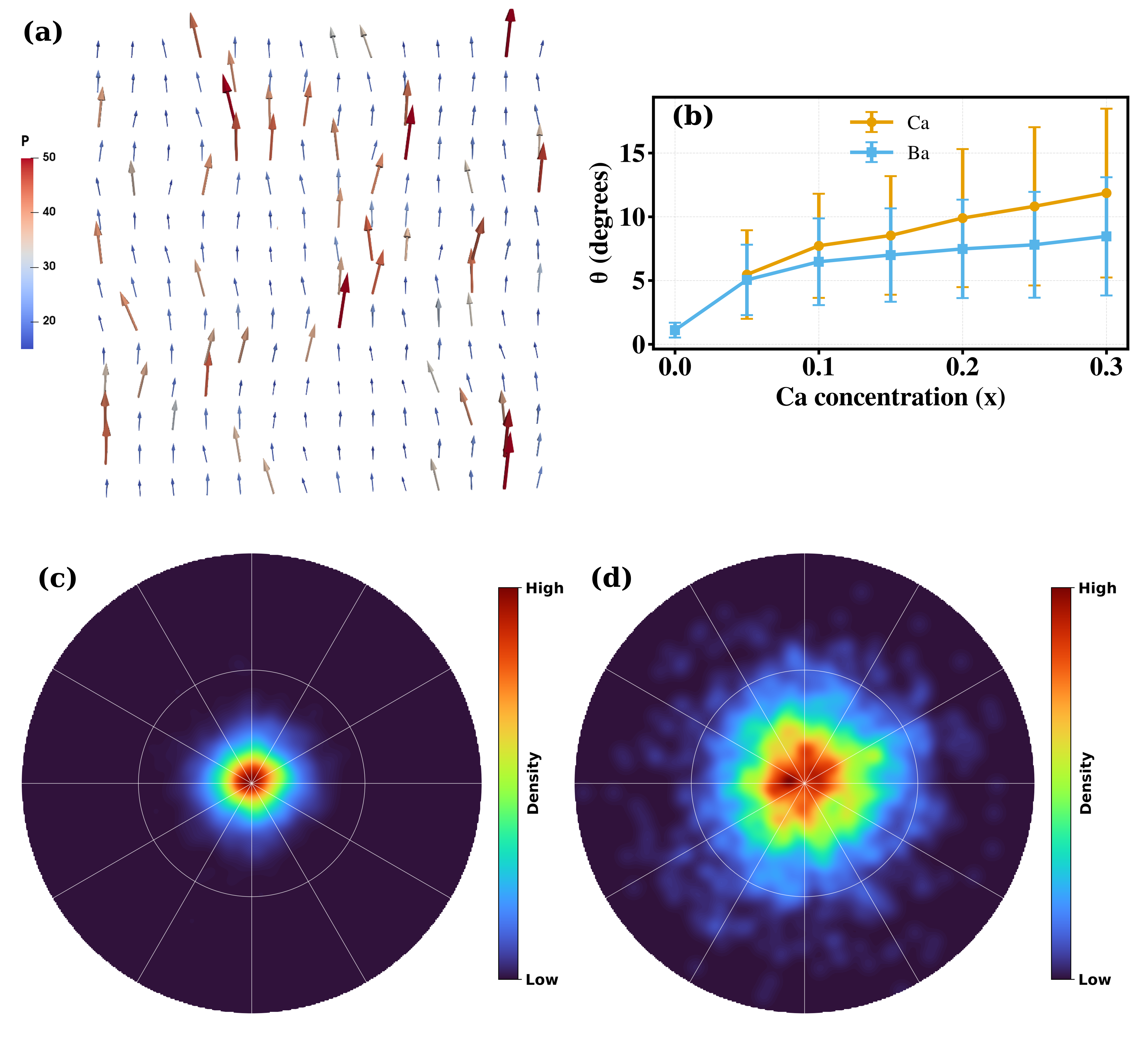}
\caption{(a) Snapshot of the local polarization pattern for the $x = 0.3$ solid solution at room temperature. The vectors illustrate the significant misalignment of local dipoles relative to the macroscopic [001] polar axis. Local polarizations are expressed in $\mu$C/cm$^2$. (b) Statistical analysis of the tilting angle: mean values and standard deviations for local polarization vectors centered at Ca ($\theta_{\mathrm{Ca}}$) and Ba ($\theta_{\mathrm{Ba}}$) sites as a function of Ca concentration. (c, d) Stereographic projections of local polarization vectors for $x = 0.05$ (c) and $x = 0.3$ (d), where the inner and outer circles correspond to 15$^\circ$ and 30$^\circ$, respectively. The transition from a concentrated distribution to a broad angular spread confirms the emergence of a highly flexible polar state at high Ca content.}
\label{fig:angle}
\end{figure*}

To quantitatively characterize this phenomenon, we define the local polarization as the dipole moment per unit volume of a perovskite unit cell, centered at the A-site (either Ca or Ba atoms). Figure~\ref{fig:angle}(a) depicts the polarization patterns for the room-temperature tetragonal phase at a Ca concentration of $x=0.3$, specifically showing unit cells within an arbitrary $z-x$ plane. Local polarizations centered at Ca atoms are considerably larger than those centered at Ba atoms, which is directly attributed to the substantial off-center displacements of Ca. These local polarization vectors are also clearly misaligned with the $\langle001\rangle$ axis. Notably, Ca doping influences not only the local polarization at the Ca sites but also, albeit to a lesser extent, the vectors centered at the Ba sites, whose misalignment increases with Ca concentration.

To rigorously quantify this misalignment, we define $\theta$ as the angle that the local polarization vector forms with the macroscopic polarization direction (the $z$-axis). Specifically, $\theta_{\mathrm{Ca}}$ and $\theta_{\mathrm{Ba}}$ are calculated as the angles between the local polarization vectors centered at the Ca and Ba sites and the [001] axis. We then investigate how the mean value and the standard deviation of these angles vary as a function of Ca concentration ($x$). This analysis allows us to characterize the overall deviation of the local polarizations from the macroscopic $\langle001\rangle$ axis and the degree of angular disorder introduced by the Ca doping. Figure~\ref{fig:angle}(b) shows that the polar vectors are tightly aligned with the [001] axis at $x = 0$, displaying a minimal mean misalignment of approximately 1 degree. Upon Ca substitution, a clear distinction emerges between the two sublattices: cells centered on Ca sites systematically exhibit significantly larger off-axis misalignments than those centered on Ba sites. Specifically, at an intermediate concentration of $x = 0.15$, the mean angle at Ca sites reaches $\sim$8.3 degrees. As the Ca content further increases up to $x = 0.3$, both the average and the dispersion of these tilting angles continue to grow, reaching values of 11.6 degrees ($\pm$6.5 degrees) for Ca sites and 8.1 degrees ($\pm$4.3 degrees) for Ba sites, respectively. This provides unambiguous spatial evidence that Ca ions act as the primary local drivers of angular disorder across the entire compositional range.

The stereographic projections in Figures~\ref{fig:angle}(c) and \ref{fig:angle}(d) provide a visual representation of the angular distribution of the local polarization vectors. Even at the lowest investigated dopant concentration ($x = 0.05$), the Ca displacement vectors already exhibit a non-negligible angular deviation from the [001] direction, departing from the behavior of the pristine limit. Furthermore, as seen for $x = 0.3$ (Fig.~\ref{fig:angle}d), the angular distribution undergoes a significant broadening. The spot in the stereograph expands into a diffuse cloud, reflecting a transition from a well-aligned state to a configuration characterized by high orientational disorder. This distribution highlights the emergence of strong local angular deviations, where the Ca sites act as centers of structural disorder that disrupt the perfect alignment of the dipolar sublattice, allowing for greater polar flexibility despite the overall tetragonal symmetry.

The significant off-axis displacements of Ca$^{2+}$ ions, along with the notable increase in angular disorder, reveal a highly heterogeneous and complex local polarization landscape in the Ca$_x$Ba$_{1-x}$TiO$_3$ solid solution. This local behavior has critical implications for the macroscopic functional properties. Specifically, the presence of local polarization vectors that are substantially misaligned with the macroscopic [001] axis suggests that the application of an external electric field may induce rotation of these local dipoles. Such rotational mechanisms are known to be a key determinant of enhanced electromechanical responses. Therefore, this observed angular disorder provides a strong microstructural basis for understanding and correlating the compositional dependence of the dielectric and piezoelectric properties.

\subsection{Impact of Local Structural Disorder on Functional Properties}

\begin{figure*}[!tp]
\includegraphics[width=\textwidth,height=0.75\textheight,keepaspectratio]{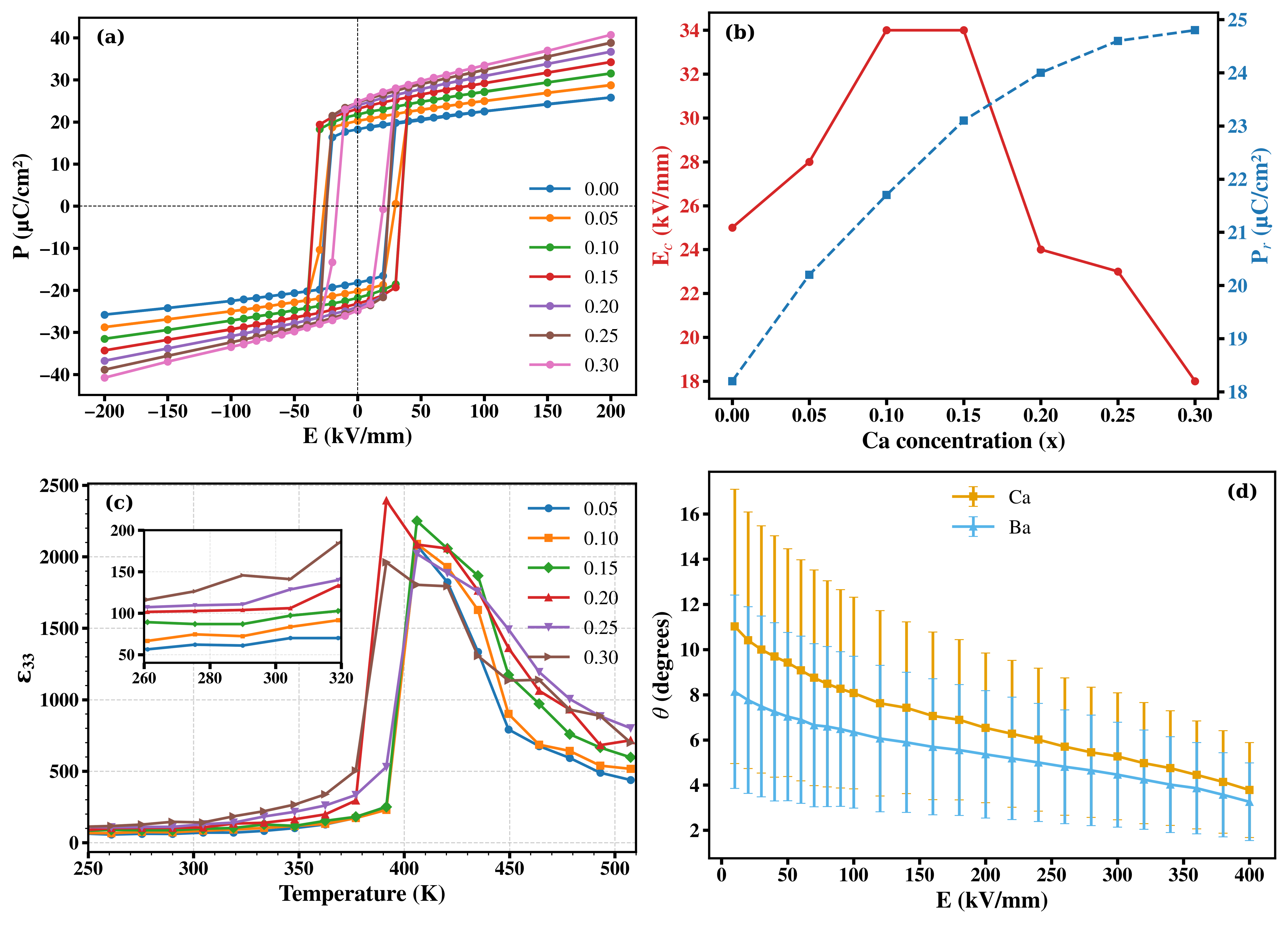}
\caption{Ferroelectric and dielectric properties versus Ca content. (a) P-E hysteresis loops for the tetragonal phase at room temperature. (b) Remnant polarization (blue, right axis) and coercive field (red, left axis). (c) Temperature dependence of the longitudinal dielectric permittivity; inset shows the behavior around room-temperature. (d) Mean values and standard deviations of tilting angles for local polarization vectors at Ca ($\theta_{\mathrm{Ca}}$) and Ba ($\theta_{\mathrm{Ba}}$) sites versus applied electric field ($x = 0.3$).}
\label{fig:ferro}
\end{figure*}

We finally investigate the effect produced by the Ca off-center displacement on dielectric, ferroelectric and piezoelectric properties of the solid solution by performing MD simulations under applied electric fields. The calculated $P$--$E$ hysteresis loops are presented in Figure~\ref{fig:ferro}(a), including the loop for pure BT for direct comparison. As is typical in atomistic simulations, the calculated coercive fields are significantly higher than those measured experimentally. The BCT solid solutions exhibit hysteresis loops with shapes similar to the pure BT system, but with distinct remnant polarization ($P_r$) and coercive field ($E_c$) values. As shown in Figure~\ref{fig:ferro}(b), $P_r$ increases monotonically with the Ca content, directly reflecting the enhanced local polarization from the off-center Ca$^{2+}$ ions, whereas $E_c$ displays a behavior that directly correlates with the tetragonality ($c/a$ ratio) shown previously in Figure~\ref{fig:phase}(b).

In addition to the hysteresis behavior, the dielectric properties along the spontaneous polarization axis [001] were evaluated through the longitudinal permittivity, $\varepsilon_{33}$. Its thermal evolution for different Ca concentrations is shown in Figure~\ref{fig:ferro}(c). As is typical for ferroelectric materials, $\varepsilon_{33}$ exhibits a sharp dielectric peak at $T_C$, followed by a continuous decrease as temperature drops further into the ferroelectric phase. The inset shows in detail the behavior around room temperature, where it is clear that $\varepsilon_{33}$ increases with increasing Ca concentration---a trend that can be related, through the Lyddane-Sachs-Teller (LST) relation, to the experimentally observed softening of the A$_1$[TO$_2$] mode \cite{b14}.

To investigate the piezoelectric response, we determined the piezoelectric coefficients ($d_{ij}$) by calculating the elastic strain changes under applied electric fields. For the room-temperature tetragonal phase, symmetry dictates that there are three independent coefficients: the longitudinal $d_{33}$, the transverse $d_{31}$, and the shear component $d_{15}$. For pure BT, our model yields a $d_{33}$ piezoelectric coefficient of 87~pC/N and a transverse $d_{31}$ coefficient of $-40$~pC/N. These results show strong agreement with the experimental values of 90~pC/N and $-32.5$~pC/N, respectively, both reported for single-crystal, mono-domain samples \cite{b31}. Table~\ref{tab:props} shows how the piezoelectric coefficients vary with Ca concentration at room temperature (other relevant data obtained in this study are summarized in the same table).

\begin{table*}[!tp]
\caption{Room-temperature properties of Ca$_x$Ba$_{1-x}$TiO$_3$ solid solutions with varying Ca content obtained from MD simulations. The data include the unit cell volume ($V_{\mathrm{cell}}$), tetragonality ratio ($c/a$), remnant polarization ($P_r$), coercive field ($E_c$), longitudinal dielectric permittivity ($\varepsilon_{33}$), and the piezoelectric coefficients ($d_{33}$, $d_{31}$, and $d_{15}$).}
\label{tab:props}
\begin{ruledtabular}
\begin{tabular}{ccccccccc}
Ca content (\%) & $V_{\mathrm{cell}}$ (\AA$^3$) & $c/a$ & $P_r$ ($\mu$C/cm$^2$) & $E_c$ (kV/mm) & $\varepsilon_{33}$ & $d_{33}$ (pC/N) & $d_{31}$ (pC/N) & $d_{15}$ (pC/N) \\
\hline
0 & 64.2 & 1.0152 & 18.2 & 25 & 62 & 87 & $-40$ & 202 \\
5 & 63.9 & 1.0171 & 20.2 & 28 & 70 & 101 & $-27$ & 135 \\
10 & 63.6 & 1.0177 & 21.7 & 34 & 83 & 109 & $-25$ & 107 \\
15 & 63.4 & 1.0179 & 23.1 & 34 & 97 & 115 & $-25$ & 99 \\
20 & 63.0 & 1.0167 & 24.0 & 24 & 106 & 126 & $-26$ & 104 \\
25 & 62.7 & 1.0160 & 24.6 & 23 & 129 & 135 & $-27$ & 116 \\
30 & 62.3 & 1.0141 & 24.8 & 18 & 141 & 147 & $-36$ & 151 \\
\end{tabular}
\end{ruledtabular}
\end{table*}

While the $d_{33}$ values show a continuous increase across the composition range, the transverse $d_{31}$ and, particularly, the shear $d_{15}$ coefficients exhibit a behavior that directly correlates with the $c/a$ tetragonality (Fig.~\ref{fig:phase}b), displaying distinct extrema around $x=0.15$. Specifically, the enhanced structural stability of the tetragonal phase at $x=0.15$ deepens the local energy wells along the polar axis, thereby increasing the energy barriers for orthogonal polarization tilting and resulting in a pronounced minimum in the shear $d_{15}$ response. The enhancement of $d_{33}$ upon Ca doping correlates with the pronounced misalignment of local polarization vectors relative to the macroscopic polar axis, as discussed in Section~\ref{sec:local}.

To analyze the local polarization response under an electric field, Figure~\ref{fig:ferro}(d) plots the variation in the tilting angles at Ca ($\theta_{\mathrm{Ca}}$) and Ba ($\theta_{\mathrm{Ba}}$) sites as a function of the applied field for $x = 0.3$. Although the field-induced angular shifts remain relatively small and subtle within the low-field regime ($<10$~kV/mm), the pre-existing angular disorder established by Ca substitution effectively softens the local energy landscape. Rather than large-scale rotations, these subtle, small-angle adjustments of local dipole orientations under an applied field enable the system to efficiently accommodate longitudinal strain, yielding a significant boost to the piezoelectric response. It should be emphasized that the magnitude of the electric fields required in MD simulations to induce polarization switching or rotation is typically much higher than experimental values---a well-known consequence of the vastly different timescales between atomistic simulations and laboratory measurements \cite{b32}. Nevertheless, the relative trends and the underlying physical mechanism, specifically how Ca-induced angular disorder promotes more compliant local environment, remain qualitatively consistent and provide a robust framework for understanding the enhanced response.

\begin{figure*}[!tp]
\includegraphics[width=\textwidth,height=\textheight,keepaspectratio]{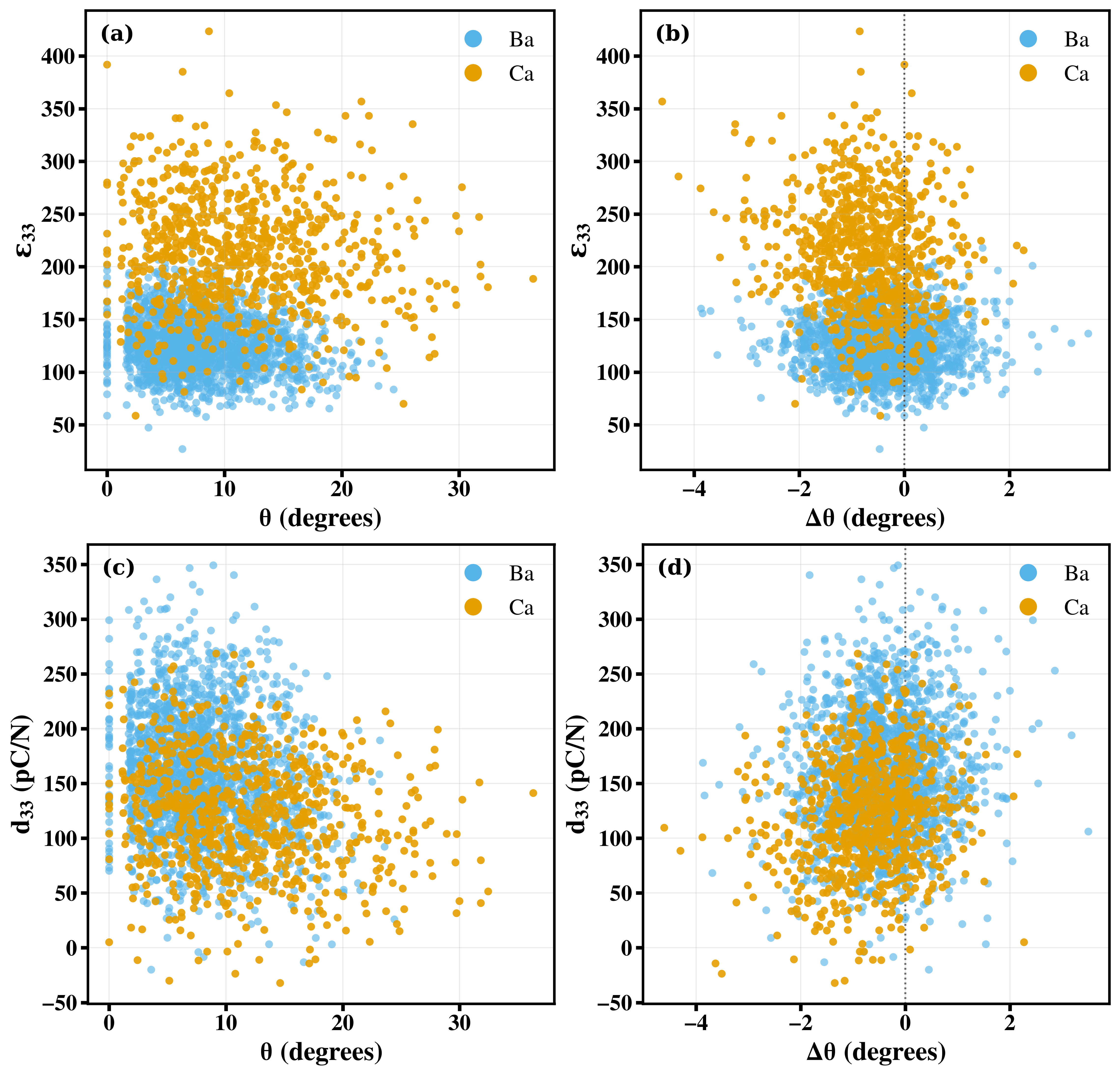}
\caption{Cell-resolved electromechanical response. Local $\varepsilon_{33}$ (a,b) and $d_{33}$ (c,d) values for individual Ca-centered (yellow) and Ba-centered (light blue) unit cells as a function of the initial tilting angle $\theta(0)$ and the field-induced angular variation $\Delta\theta = \theta(E = 10~\mathrm{kV/mm}) - \theta(0)$, calculated for $x=0.30$. The absence of a direct site-by-site correlation between local angular disorder and individual cell response highlights the collective, long-range nature of the dielectric and piezoelectric enhancement.}
\label{fig:cell}
\end{figure*}

To gain deeper insight into the relationship between angular disorder and electrical response at local scale, we calculated the individual contributions of Ca-centered and Ba-centered unit cells to the longitudinal $\varepsilon_{33}$ and $d_{33}$ components by analyzing variations in local polarization and strain under an applied electric field of 10~kV/mm. Figure~\ref{fig:cell} shows the local $\varepsilon_{33}$ and $d_{33}$ values for individual Ca (yellow points) and Ba (light blue points) unit cells as a function of both the initial $\theta(0)$ and the field-induced angular variation $\Delta\theta = \theta(E = 10~\mathrm{kV/mm}) - \theta(0)$, for $x = 0.3$.

\begin{figure}[tbp]
\includegraphics[width=\columnwidth]{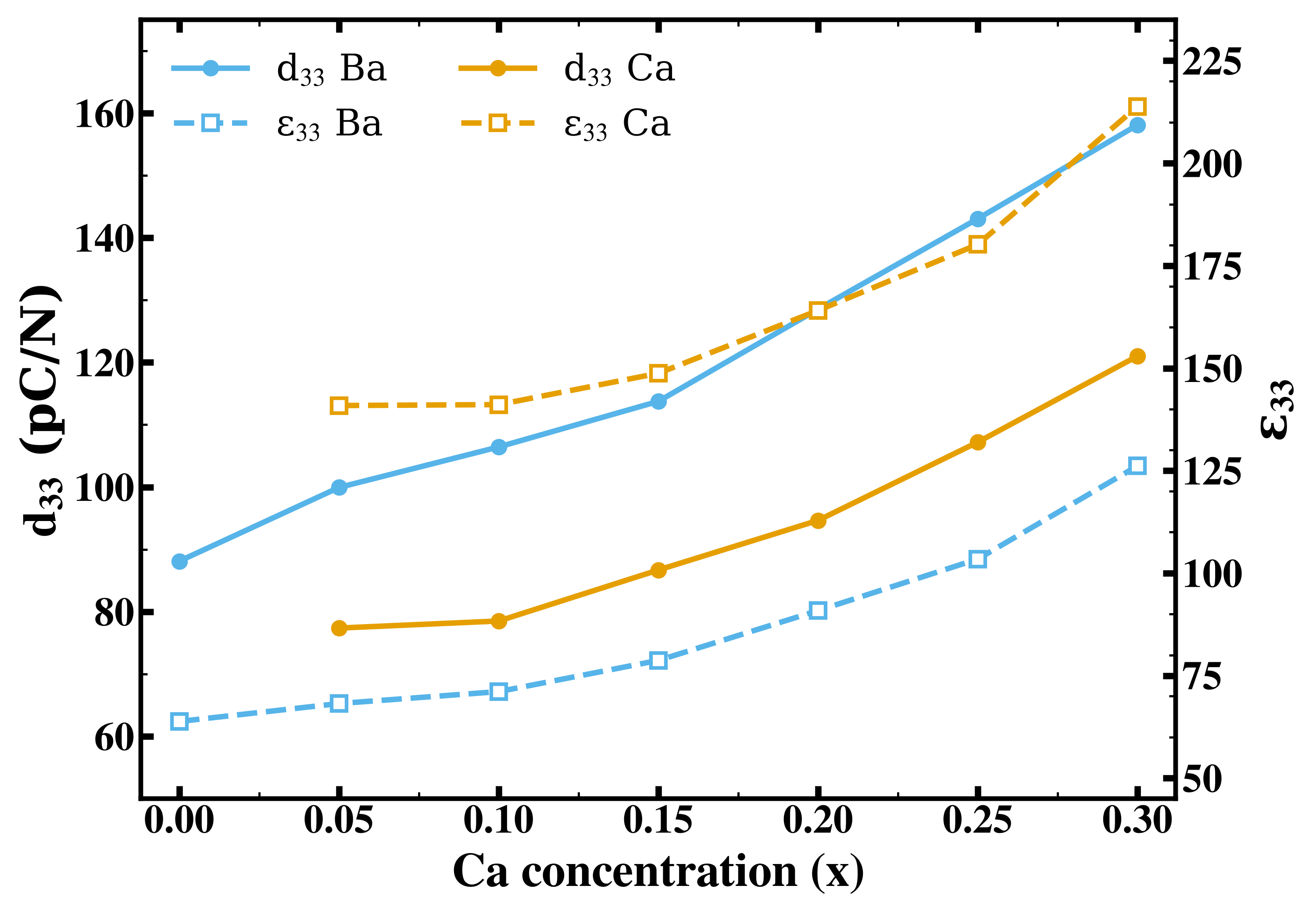}
\caption{Concentration dependence of cell-resolved electromechanical contributions. Comparison of the average $\varepsilon_{33}$ and $d_{33}$ values for Ca-centered and Ba-centered unit cells across different Ca concentrations ($x = 0$ to 0.30). The systematic enhancement of the Ba-matrix response, coupled with the consistently higher local permittivity of Ca-centered cells, demonstrates that Ca acts as a structural catalyst that softens the global energy landscape, allowing the dominant Ba-sublattice to amplify the longitudinal piezoelectric response in a cooperative manner.}
\label{fig:conc}
\end{figure}

Surprisingly, no direct point-to-point correlation is observed between the magnitude of individual cell responses and their local angular disorder. Rather than being a strictly localized site-by-site effect, these results indicate that the observed dielectric and piezoelectric enhancements originate from a collective phenomenon. To further quantify these contributions, we performed a cell-resolved analysis, which reveals a clear and persistent trend in how Ca and Ba sublattices differently impact the dielectric and piezoelectric properties. The local decomposition shown in Figure~\ref{fig:cell} suggests that the Ca cells contribute more efficiently to the high dielectric response than the Ba cells. Conversely, the $d_{33}$ decomposition reveals a clear and persistent trend: the Ba cells contribute more efficiently to the longitudinal piezoelectric response than the Ca cells, even though the overall enhancement of $d_{33}$ is structurally rooted in the Ca incorporation. The average Ca and Ba contributions to $\varepsilon_{33}$ and $d_{33}$ across the different Ca concentrations $x$ are summarized in Fig.~\ref{fig:conc}.

The cell-resolved analysis of $\varepsilon_{33}$ provides direct quantitative evidence that the Ca sublattice displays systematically higher permittivity values compared to the Ba sublattice across all compositions. For instance, at $x = 0.15$, $\varepsilon_{33}$(Ca) reaches 155 compared to 78 for $\varepsilon_{33}$(Ba), which confirms that the Ca$^{2+}$ ion acts as a structural catalyst, where its persistent off-center displacement and associated angular flexibility locally weaken the energy barriers, creating highly polarizable centers. Conversely, the $d_{33}$ decomposition reveals that Ba cells contribute more efficiently. This behavior reflects a fundamental distinction between the dielectric and piezoelectric mechanisms. Because piezoelectricity requires field induced lattice deformation, the applied electric field triggers a more efficient elastic response within the softer Ba-bearing sub-lattice. Thus, Ca doping indirectly boosts $d_{33}$ by destabilizing the rigid framework, allowing the dominant Ba sub-lattice to undergo greater field-induced mechanical strain. As shown in Fig.~\ref{fig:conc}, $d_{33}$(Ba) exhibits a continuous increase with Ca content, rising from 88~pC/N at $x = 0$ to 113~pC/N at $x = 0.15$, and reaching 160~pC/N at $x = 0.30$. This systematic enhancement of the Ba matrix response quantitatively proves that the local angular disorder induced by Ca effectively softens the global energy landscape, allowing the dominant Ba sublattice to accommodate and amplify the longitudinal strain in a cooperative manner. This is consistent with previous studies attributing the enhanced electromechanical response to the overall softening of A-site--O vibrational modes \cite{b14}, which inherently represents a lattice-wide, collective phonon effect. However, our cell-resolved analysis goes a step further by revealing how the Ca and Ba sublattices drive this collective phenomenon.

We also note that our findings align with the concept of configurational local polarization fluctuations, recently introduced as a generic fingerprint for enhanced piezoelectricity in perovskites \cite{b33}. This phenomenological model demonstrates that high values of fluctuating local polarization---which quantitatively account for both the magnitude and spatial orientational disorder of local polar displacement vectors---are intrinsically linked to a reduced local potential energy stiffness, thereby facilitating polarization variations under external fields. A detailed analysis linking our results with Ref.~\cite{b33} through the evaluation of the fluctuating local polarization parameter ($P_{\mathrm{FL}}$) as a function of Ca concentration is presented in Section 2 of the SM\chg{~\cite{bSM}}. Our first-principles-based atomistic simulations provide direct microscopic validation of this framework, showing that Ca substitution in BaTiO$_3$ acts as a key tuner for these spatial fluctuations precisely through the enhancement of local angular disorder. Interestingly, while atom-resolved analyses reveal that Ca drives the sustained increase in the $P_{\mathrm{FL}}$ parameter with concentration $x$, the macroscopic enhancement of the piezoelectric coefficient is fundamentally governed by the more compliant Ba sublattice.

This dual sublattice behavior is deeply linked to the interplay between local volumetric changes (Fig.~\ref{fig:phase}c) and off-center angular disorder (Fig.~\ref{fig:angle}b). Due to the smaller ionic radius of Ca$^{2+}$ compared to Ba$^{2+}$, Ca-bearing cells undergo a local volume contraction, creating a highly constrained environment that limits their direct longitudinal piezoelectric contribution compared to the more compliant Ba cells. However, rather than a mere volume effect, this localized size mismatch acts as a static precursor that stabilizes pronounced off-center displacements and angular fluctuations. Consequently, this specific local disorder reduces the collective restorative force of the host framework, allowing the surrounding Ba sublattice to deform much more efficiently under an applied electric field. This provides a clear physical rationale for our cell-resolved findings: the Ca configuration structurally triggers the state of polar flexibility via its unique angular disorder, while the deformable Ba matrix executes the bulk of the enhanced macroscopic $d_{33}$ response. This dual-sublattice mechanism is absent, for example, in Sr-doped BaTiO$_3$, where the $d_{33}$ coefficient decreases monotonically with Sr content \cite{b34}. In that system, Sr$^{2+}$ substitution induces a conventional local volume contraction but fails to trigger significant off-center angular disorder, thereby lacking the local mechanism required to enhance polar flexibility. Ultimately, this contrast underscores that the mere presence of dopants or volume changes is not sufficient; rather, it is the specific nature of the induced local angular disorder that dictates the electromechanical outcome.

In a broader context, the insights gained from this framework provide a robust foundation for understanding electromechanical enhancements in more complex, high-performance lead-free solutions, like the ultrahigh piezoelectric response observed in (Ba,Ca)(Zr,Ti)O$_3$ (BCZT). Beyond explaining existing materials, our findings highlight that tuning local angular disorder---rather than relying solely on global symmetry transitions---serves as a powerful strategy for designing next-generation lead-free piezoceramics.

\section{Conclusions}

In this work, we employed a multiscale simulation approach to systematically investigate the finite-temperature behavior and functional properties of Ca$_x$Ba$_{1-x}$TiO$_3$ (BCT) solid solutions. Our study provides a comprehensive atomic-level understanding that successfully bridges macroscopic properties with underlying local structural phenomena.

A key finding was the successful construction of the temperature--composition phase diagram, which accurately establishes that both the Curie temperature ($T_C$) and the unit-cell tetragonality ($c/a$) reach their maximum values at $x=0.15$. This result is critical as it resolves long-standing experimental ambiguities by demonstrating that A-site substitution stabilizes the ferroelectric phase through a synergistic effect between lattice contraction and Ca-induced local displacements. Furthermore, our dynamical analysis confirmed the unique role of the Ca$^{2+}$ ion, which exhibits a remarkably large and persistent off-center displacement without hopping-type relaxation, identifying size-mismatch as the primary structural driving force that distinguishes Ca from conventional relaxational dopants.

Crucially, local polarizations in the room-temperature tetragonal phase are significantly misaligned with the [001] polar axis. This Ca-induced angular disorder introduces a concentration-dependent polar flexibility that softens the overall energy landscape and enhances the collective polar compliance under an applied electric field. Within this correlated framework, the enhancement operates through a cooperative dual-sublattice mechanism: the rigid, contracted Ca sublattice serves as a static structural catalyst that elastically softens the host matrix via local volume contraction and angular disorder, while the compliant Ba sublattice accommodates and dominates the resulting macroscopic longitudinal piezoelectric strain.

In summary, this study bridges microscopic lattice mechanics with macroscopic performance, establishing that local angular disorder and the dual-sublattice mechanism are powerful avenues for engineering high-performance lead-free piezoelectrics.

\begin{acknowledgments}
This work was supported by Consejo Nacional de Investigaciones Científicas y Técnicas de la República Argentina (CONICET). MGS thanks support from Consejo de Investigaciones de la Universidad Nacional de Rosario (CIUNR). We acknowledge the financial support of the Project 101236483-3D-TOPO-HORIZON-MSCA-2024-SE-01.

\chg{M.B.}: Methodology -- Visualization -- Software -- Validation -- Formal analysis -- Investigation -- Data Curation -- Writing - Review \& Editing. \chg{R.M.}: Conceptualization -- Software -- Validation -- Investigation -- Data Curation -- Writing - Review \& Editing. \chg{M.S.}: Methodology -- Software -- Validation -- Investigation -- Writing - Review \& Editing. \chg{M.G.S.}: Conceptualization -- Validation -- Investigation -- Writing -- Original Draft -- Supervision.
\end{acknowledgments}
\vspace{0.5cm}

\section*{\chg{Data Availability}}
All data are in the main text or the Supplementary Material. More details and access to the raw and processed data will be made available on request.

\section*{\chg{Conflicts of Interest}}
The authors declare that they have no known competing financial interests or personal relationships that could have appeared to influence the work reported in this paper.

\section*{\chg{AI Use Disclosure}}
During the preparation of this work, the authors used Google Gemini in order to improve spelling and readability. After using this tool, the authors carefully reviewed and edited the content word by word and take full responsibility for the content of the publication.

\end{document}